\documentclass[twocolumn]{aastex631}

\newcommand{\RV}{\ensuremath{R(V)}}
\newcommand{\Ithree}{\ensuremath{I_{3.3}}}
\newcommand{\rat}{\ensuremath{I_{3.4}/I_{3.3}}}
\newcommand{\qpah}{\ensuremath{q_{\rm PAH}}}
\newcommand{\um}{\ensuremath{\mu{\rm m}}}

\shorttitle{3.4/3.3\,$\mu$m emission and $R(V)$ across the sky}
\shortauthors{Yang et al.}

\begin{document}

\title{A Higher 3.4/3.3\,$\mu$m Emission Ratio Accompanies Steeper Optical Extinction Curves across the Sky}

	\correspondingauthor{Yong Yang}
\email{yongyang@kmu.edu.cn}

\author[0000-0002-4028-1893]{Yong Yang}
\affiliation{School of Physical Science and Technology, Kunming University, Kunming 650214, People's Republic of China}

\author[0009-0006-9121-1736]{Jiamin Li}
\affiliation{School of Physical Science and Technology, Kunming University, Kunming 650214, People's Republic of China}

\author[0009-0004-3142-740X]{Jiancheng Jiang}
\affiliation{School of Physical Science and Technology, Kunming University, Kunming 650214, People's Republic of China}

\begin{abstract}
The optical extinction curve, characterized by \RV, varies across the Galaxy, but the grain property that sets it is unknown. In five translucent clouds, \RV\ is lower where dust-model fits give a higher mass fraction of polycyclic aromatic hydrocarbons (PAHs), which has been attributed to PAH growth. We test this interpretation with SPHEREx maps and spectra of the 3.3\,\um\ aromatic band and the adjacent 3.4--3.5\,\um\ emission, and \RV\ from Gaia XP spectra. At fixed extinction, dust temperature, and radiation field, the 3.4/3.3\,\um\ ratio is higher where \RV\ is lower. This holds in all five clouds and across the sky at $|b|>5^\circ$ outside them, where the relation is negative in 117 of 121 sky regions of about $15^\circ$. In both samples \RV\ falls by about 0.04 for each 0.1 rise in the ratio (a lower limit). The PAH mass fraction shows no consistent trend: at fixed extinction it anticorrelates with \RV\ in the clouds but correlates with it across the sky, and the 3.3\,\um\ emission per unit dust does not rise toward low \RV. Stacked spectra of four clouds trace the higher ratio to a broad emission excess at 3.40--3.56\,\um, which remains significant ($4.9\sigma$) when the samples are matched in these quantities. Its width disfavors the hot band of small, hot PAHs and favors aliphatic C--H sub-bands. Steeper extinction curves are thus more closely associated with the aliphatic content of small carbonaceous grains than with PAH abundance, and models in which PAH growth lowers \RV\ must also explain this emission.
\end{abstract}


\section{Introduction}\label{sec:intro}

The wavelength dependence of interstellar extinction varies across the Milky Way and is commonly characterized by $\RV=A_V/E(B-V)$ \citep{Cardelli1989,Schlafly2016}. Extinction corrections assume a curve, so these variations propagate into stellar parameters, dust maps, and the standardization of Type~Ia supernovae \citep{Fitzpatrick1999,BroutScolnic2021}; changes in the abundance of polycyclic aromatic hydrocarbons (PAHs) also bias far-infrared reddening maps \citep{Lee2025}. Which grain property sets \RV, however, remains unresolved. Gaia XP spectra of about $10^8$ stars now allow three-dimensional mapping of \RV\ \citep{ZhangGreen2025}, and in translucent clouds \citet[][hereafter ZHG25]{ZHG25} found that \RV\ is lower where the PAH mass fraction \qpah\ is higher. They proposed that PAHs or other small carbonaceous grains grow by accretion and steepen the optical extinction curve.

This interpretation relies on \qpah\ inferred by fitting the \citet{DraineLi2007} model to broadband infrared photometry. The inferred \qpah\ depends on the assumed radiation field and is coupled to the fitted starlight intensity $U_{\min}$ \citep{Planck2016XXIX}. Spectrally resolved PAH emission allows a more direct test. SPHEREx \citep{Dore2014,Bock2026} observes the whole sky at 0.75--5\,\um\ with $\lambda/\Delta\lambda\approx35$--130, and \citet{CepedaArroita2026} have released all-sky maps of the 3.3\,\um\ aromatic C--H band and of the 3.4--3.5\,\um\ emission at adjacent wavelengths. SPHEREx data have already been used to map PAH emission, PAH abundance, and dust reddening \citep{Murgia2026,Lee2026,Saydjari2026} and aliphatic fractions in NGC~7023 \citep{Boersma2026}.

Quantities built on the 3.3\,\um\ band carry complementary information: the 3.3\,\um\ emission per unit dust traces the abundance of the smallest PAHs \citep{Tielens2008}, the 3.4/3.3 ratio rises with the fraction of aliphatic C--H \citep{LiDraine2012,Yang2013} and with the anharmonic hot band of small, hot molecules \citep{Barker1987}, and the 3.3/12\,\um\ ratio falls as PAHs grow \citep{DraineLi2007,Maragkoudakis2020,Draine2021}. We compare these quantities with Gaia XP measurements of \RV\ in the five clouds studied by ZHG25, test whether the relation holds across the sky, and use SPHEREx Level-2 spectra of four clouds to examine the carrier of the 3.4\,\um\ emission. Together, these tests ask whether PAH abundance is the grain property that tracks \RV; we find that the 3.4--3.5\,\um\ emission tracks it more consistently.

\section{Data and Methods}\label{sec:data}

\subsection{Extinction, emission, and dust maps}
We obtain \RV\ from the extinction-curve catalog of \citet{ZhangGreen2025}, derived from Gaia DR3 XP spectra \citep{Gaia2016,Gaia2023,DeAngeli2023} and available on Zenodo \citep{ZGdata}. We select stars with quality flags of 0, 2, 4, or 6, $E>0.1$, $\sigma_\xi<0.2$, and distances behind the target cloud (Table~\ref{tab:clouds}). In each $0.1^\circ$ bin with at least five stars, we compute $R_{55}=\langle A_{550}\rangle/\langle A_{440}-A_{550}\rangle$ with inverse-variance weights and convert it to $\RV=1.1R_{55}+0.07$ following ZHG25. We retain bins with $A_{V,\min}<A_V<3$, where $A_{V,\min}$ is 0.15--0.3\,mag. The median reddening of stars in front of, just behind, and far behind each cloud gives the fraction of the reddening produced by the cloud, $f_{\rm cloud}=(E_{\rm near}-E_{\rm fg})/E_{\rm far}$.

The SPHEREx maps of \citet[][hereafter the IAC maps]{CepedaArroita2026} provide the destriped intensities of the 3.3\,\um\ Drude component, \Ithree, and of the 3.4--3.5\,\um\ Gaussian component, $I_{3.4}$. We mask pixels flagged by reliability bits 0--4, and also bit 5 for $I_{3.4}$. Dust radiance $\mathcal{R}$ and $T_d$, the effective temperature of a modified-blackbody fit, come from the Planck GNILC model \citep{Planck2016XLVIII}, and \qpah\ and $U_{\min}$ from the \citet{DraineLi2007} fits of \citet{Planck2016XXIX}, as in ZHG25. We use $P_1\equiv\Ithree/\mathcal{R}$ as a proxy for the abundance of small PAHs and $U_{\rm ind}\equiv\mathcal{R}/A_V$ as a radiation-field proxy independent of the dust-model fit. With the IRIS reprocessing \citep{MivilleDeschenes2005} of the IRAS 12\,\um\ data \citep{Neugebauer1984}, we use $S_{12}\equiv\Ithree/(\nu I_\nu)_{12}$ as a size indicator, because the 3.3\,\um\ band arises in smaller PAHs than the 11.3 and 12.7\,\um\ bands in the 12\,\um\ filter \citep{LiDraine2001,Draine2021}. All maps have resolutions of $5'$ or better and are averaged into the $0.1^\circ$ bins.

Partial correlations are Pearson correlations between rank residuals after linear regression on the ranks of $A_V$, $T_d$, and $U_{\min}$, computed within each cloud so that differences between the cloud means do not contribute. Uncertainties come from bootstrap resampling of $1^\circ$ sky blocks.

\subsection{Sky-wide sample}\label{sec:skydata}
To test whether the relation extends beyond these clouds, we take \RV\ and $A_V$ from the 3-D map of \citet{ZhangGreen2025}, integrated to the farthest distance with a valid $R_{55}$ provided that this includes at least 80\% of the total $A_V$. In the five clouds this map reproduces our \RV\ ($\rho=0.88$--0.94) and the \rat\ partial correlation (Appendix~\ref{app:3d}). We average the SPHEREx and Planck maps into its $13.7'$ HEALPix \citep{Gorski2005} pixels and keep pixels at $|b|>5^\circ$ with $0.3<A_V<3$ and a 3.4\,\um\ S/N above 3, excluding the five clouds, the Magellanic Clouds, and seven nearby star-forming regions and reflection nebulae. Of the 185\,952 pixels that pass these cuts, 185\,212 lie in the 121 HEALPix tiles of $14.7^\circ$ ($N_{\rm side}=4$) with at least 100 pixels each and form the sample. We treat each tile as a cloud, computing ranks and partial correlations within it, and combine the tiles with a random-effects mean. The selection, controls, and criteria for a positive result were fixed before the test was run (Appendix~\ref{app:sky}).

\subsection{Level-2 spectra}\label{sec:l2}
Because the published maps assume fixed spectral profiles, we also analyze SPHEREx Level-2 images of six $1^\circ$ fields in each of Perseus, Aquila~S, California, and Orion~A. The fields were chosen from the IAC maps to span the observed range of \rat\ and maximize the internal spread of \rat\ and \RV. Their selection did not use the sign of the relation, and all refit correlations are measured within fields. All fields avoid star-forming regions. We use the DR1 spectral images for the first survey year and quick-release (QR3) images thereafter; the IAC maps are based on the earlier QR2 images. After masking, zodiacal-light subtraction, and removal of per-exposure offsets, we average the intensities in $0.05^\circ$ cells. Each $0.1^\circ$ bin then has about 110 spectral samples between 3.0 and 3.82\,\um. We fit each bin with a quadratic continuum and five band models convolved with the channel response (Appendix~\ref{app:subband}): model A, a 3.29\,\um\ Drude profile plus a 3.45\,\um\ Gaussian, gives the integrated ratio of its two components, hereafter the model-A ratio, and the others test how this ratio depends on the assumed profiles.

We then stack the continuum-subtracted spectra, each normalized by its own 3.3\,\um\ flux, in terciles of \RV. To account for the correlations of \RV\ with $A_V$, $U_{\min}$, and $T_d$, we also compare the lowest and highest terciles using propensity-score overlap weights \citep{Li2018}. A logistic regression on linear, quadratic, and cross terms in these variables, refit in every bootstrap resample, gives the probability $p$ that a bin belongs to the lowest tercile; weighting low-tercile bins by $1-p$ and high-tercile bins by $p$ equalizes the weighted means of all these terms. We repeat this with $U_{\rm ind}$ in place of $U_{\min}$ and build the balanced stacks from weighted medians. We compare the stacked spectra using $r_{3.4}$, the ratio of the integrated continuum-subtracted intensities over 3.40--3.56 and 3.22--3.34\,\um. This ratio differs in absolute value from the model-A ratio, so we compare differences only within each definition.

\section{Results}\label{sec:results}

\subsection{Lower \RV\ accompanies a higher 3.4/3.3 ratio}

\begin{deluxetable*}{lcccccccc}
\tablecaption{Clouds, samples, and correlations with \RV\label{tab:clouds}}
\tablehead{\colhead{Cloud} & \colhead{$d_\star$ (kpc)} & \colhead{$N_{\rm bin}$} & \colhead{med.\ \RV} & \colhead{med.\ $f_{\rm cloud}$} &
\colhead{$\rho(\RV,\rat)$} & \colhead{partial: \rat} & \colhead{partial: \qpah} & \colhead{partial: $P_1$}}
\startdata
Perseus     & 0.40--1.20 & 9109 & 2.99 & 0.65 & $-0.48\pm0.04$ & $-0.40\pm0.03$ & $-0.14\pm0.04$ & $+0.11\pm0.05$ \\
Aquila S    & 0.20--1.00 & 7869 & 2.97 & 0.90 & $-0.63\pm0.03$ & $-0.33\pm0.02$ & $-0.08\pm0.03$ & $-0.16\pm0.04$ \\
California  & 0.60--1.40 & 8796 & 2.90 & 0.47 & $-0.39\pm0.05$ & $-0.16\pm0.05$ & $+0.10\pm0.05$ & $+0.03\pm0.06$ \\
Orion A     & 0.55--1.30 & 3702 & 3.19 & 0.72 & $-0.66\pm0.04$ & $-0.19\pm0.05$ & $+0.12\pm0.05$ & $-0.08\pm0.09$ \\
Ursa Major  & 0.50--1.20 &  524 & 2.64 & 0.79 & $-0.32\pm0.06$ & $-0.19\pm0.05$ & $-0.05\pm0.04$ & $-0.09\pm0.07$ \\
\hline
Pooled & & 30000 & & & $-0.51\pm0.02$ & $-0.29\pm0.02$ & $-0.02\pm0.03$ & $+0.01\pm0.03$ \\
Random effects & & & & & & $-0.26\pm0.05$ & $-0.01\pm0.05$ & $-0.04\pm0.06$ \\
\hline
All sky, 121 tiles & $>1$ & 185\,212 & 3.16 & \nodata & $-0.49$ & $-0.30\pm0.01$ & $+0.08\pm0.01$ & $+0.25\pm0.02$ \\
\enddata
\tablecomments{$d_\star$ is the distance range of the stars used for \RV. Partial correlations control for $A_V$, $T_d$, and $U_{\min}$; pooled values combine within-cloud rank residuals, and random-effects values average the per-cloud partials. Errors are from $1^\circ$ block bootstraps. Without controls, $\rho(\RV,\qpah)=-0.02$ to $-0.45$ in the clouds. The all-sky row uses \RV\ and $A_V$ from the 3-D map in the $13.7'$ pixels of the 121 tiles (Section~\ref{sec:skydata}); $\rho$ is the median over tiles, and the partials are random-effects means over tiles with $0.9^\circ$ block-bootstrap errors.}
\end{deluxetable*}

\begin{figure*}
\plotone{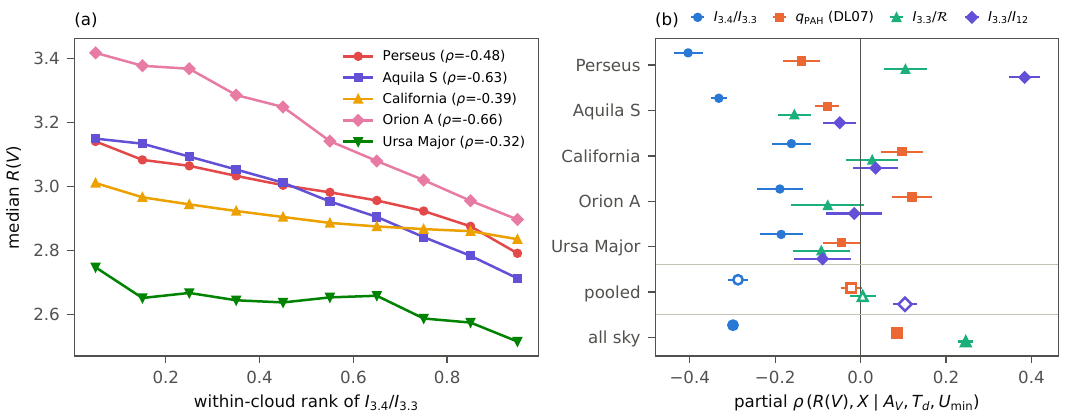}
\caption{(a) Median \RV\ as a function of the within-cloud rank of \rat. (b) Partial correlations of \RV\ with \rat, \qpah, $P_1=\Ithree/\mathcal{R}$, and $S_{12}=\Ithree/I_{12}$ at fixed $A_V$, $T_d$, and $U_{\min}$, with block-bootstrap errors. Open symbols show pooled values; the bottom row shows random-effects means over the sky-wide tiles (Section~\ref{sec:sky}; $S_{12}$ not measured).}
\label{fig:multi}
\end{figure*}

The ratio \rat\ anticorrelates with \RV\ in all five clouds, and the binned relations are monotonic (Figure~\ref{fig:multi}a). The Spearman coefficients range from $-0.32$ to $-0.66$ (Table~\ref{tab:clouds}). At fixed $A_V$, $T_d$, and $U_{\min}$, the partial correlation is negative in every cloud at more than $3\sigma$. The differences among clouds exceed the statistical uncertainties ($\chi^2=31$ for four degrees of freedom), so we combine them with a random-effects mean \citep{DerSimonian1986}, $-0.26\pm0.05$. The correlation is weakest in California, where the cloud produces less than half of the reddening, and in Orion~A, where $A_V$ correlates strongly with both \RV\ and the 3.4/3.3 ratio.

The anticorrelation does not depend on the analysis choices. It remains for every combination of control variables we considered ($-0.28$ to $-0.51$; Appendix~\ref{app:controls}), when the cloud's share of the reddening, the foreground fraction, and the number of stars per bin are also controlled (Appendix~\ref{app:sys}), for the sample selection of ZHG25 (Appendix~\ref{app:zhg}), and for \RV\ from the integrated 3-D map of \citet{ZhangGreen2025} (Appendix~\ref{app:3d}). Two caveats apply. First, in Aquila~S and Orion~A the correlation is dominated by cloud-scale variations, so the independent samples are far fewer than the bins. Second, the differential 3-D maps are still too noisy to isolate \RV\ within each cloud's distance range (Appendix~\ref{app:3d}), so our \RV, like the emission, is integrated along the line of sight.

\subsection{The relation across the sky}\label{sec:sky}

\begin{figure*}
\plotone{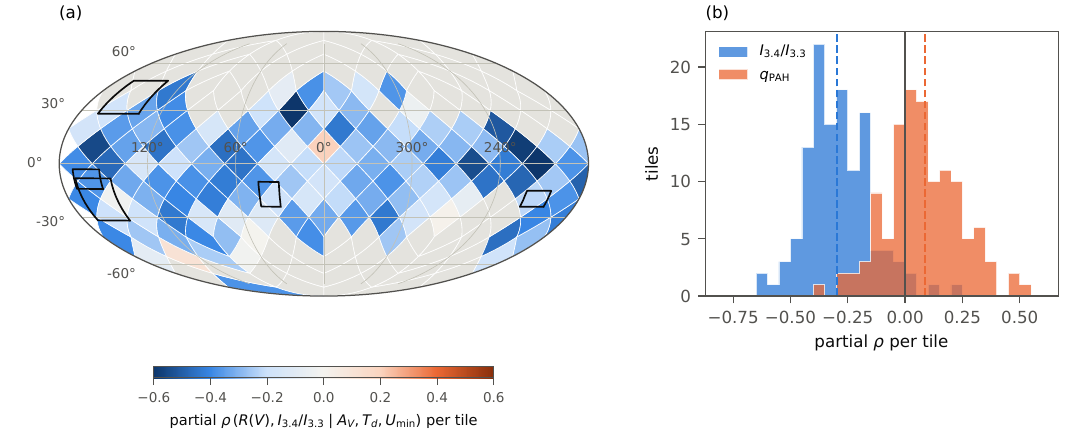}
\caption{Sky-wide test (Section~\ref{sec:skydata}). (a) Partial correlation of \RV\ with \rat\ at fixed $A_V$, $T_d$, and $U_{\min}$ in each $14.7^\circ$ HEALPix tile with at least 100 selected $13.7'$ pixels (Galactic coordinates; longitude increases to the left). Gray tiles have too few pixels; black outlines mark the five excluded clouds. (b) Distributions of the tile partial correlations for \rat\ and \qpah; dashed lines mark their random-effects means.}
\label{fig:sky}
\end{figure*}

The relation found in the five clouds holds across the sky (Figure~\ref{fig:sky}). At fixed $A_V$, $T_d$, and $U_{\min}$, the partial correlation is negative in 117 of the 121 tiles, and their random-effects mean, $-0.30\pm0.01$, matches that of the five clouds. Reading \RV\ at Galactic longitudes shifted by 10--$40^\circ$ removes the correlation ($+0.005\pm0.016$), so unrelated large-scale structure does not produce it. Most of the sample lies in diffuse and translucent gas (median $A_V=0.64$).

Neither the preset variants of the analysis nor further controls change this result, and \RV\ recomputed from the stars in five random fields gives the same or a stronger relation (Appendix~\ref{app:sky}). The partial lies between $-0.24$ and $-0.33$ for every variant, Galactic hemisphere, and additional control, including the far-infrared emissivity index $\beta$ of the Planck dust model. The relation strengthens to $-0.37$ without $A_V$ among the controls (it may mediate rather than confound the relation if grains change in denser gas) and to $-0.36$ in the half of the pixels with the highest 3.4\,\um\ S/N. Its strength varies between tiles by more than the errors allow, but none of the tile properties we examined accounts for much of this scatter.

The clouds and the sky also agree in physical units. At fixed $A_V$, $T_d$, and $U_{\min}$, \RV\ falls by $0.038\pm0.007$ for each rise of 0.1 in \rat\ in the five clouds and by $0.039\pm0.002$ across the sky. Both are lower limits. Noise in the ratio flattens the slope, and across the sky the smoothing of the 3-D map flattens it further: in five random fields, stellar \RV\ gives a slope 1.4 times steeper than the map (Appendix~\ref{app:sky}). The ratio also explains several times more of the residual variance of \RV\ than \qpah\ does (3--15\% against 0.2--3\% in the clouds, 7\% against 1\% in the tiles).

\subsection{PAH abundance and size}\label{sec:abund}

The PAH mass fraction does not track \RV\ in this way. Without controls, \qpah\ anticorrelates with \RV\ in every cloud, as ZHG25 found, but its partial correlation depends on how the radiation field is represented (Appendix~\ref{app:controls}). It is $-0.17$ with $A_V$ and $T_d$ as controls and $-0.16\pm0.03$ when $U_{\rm ind}$ is added, but $-0.02\pm0.03$ when the fitted $U_{\min}$ is added, as expected from the degeneracy between these two fitted parameters ($\rho=-0.19$ to $-0.72$ between \qpah\ and $U_{\min}$ within each cloud). Across the sky, \qpah\ anticorrelates only weakly with \RV\ in a typical tile (median $\rho=-0.11$), and at fixed extinction and radiation field the correlation turns positive ($+0.08\pm0.01$, and $+0.09$ to $+0.10$ without $U_{\min}$ or $A_V$ among the controls). With $A_V$ and $T_d$ as controls in both samples, the \qpah\ partial thus changes sign from $-0.17$ in the clouds to $+0.09$ across the sky, whereas the \rat\ partial is $-0.33$ and $-0.30$ in the two samples.

The 3.3\,\um\ emission per unit dust does not rise toward low \RV. The proxy $P_1$ is uncorrelated with \RV\ in the combined sample of the five clouds ($+0.01\pm0.03$), but across the sky it is lower toward low \RV\ (partial $+0.25\pm0.02$, positive in 88\% of the tiles), and in the clouds other normalizations of \Ithree\ give partials between $-0.06$ and $+0.38$ (Appendix~\ref{app:controls}). A higher abundance of small PAHs at low \RV\ would produce negative correlations for all of these measures, if the other factors governing the emission were unchanged.

The size indicator $S_{12}$, measured only in the clouds, shows no consistent trend (Figure~\ref{fig:multi}b). Its partial correlation with \RV\ is $+0.38\pm0.04$ in Perseus and between $-0.09$ and $+0.04$ in the other clouds. In our thermal model, enlarging the existing PAHs to raise their mass by 90\% at fixed number, as proposed by ZHG25, would lower $S_{12}$ by 20--35\%. The positive Perseus value arises only on scales above $1^\circ$ and may partly reflect residual zodiacal emission in the IRAS map (Appendix~\ref{app:size}).

\begin{figure*}
\plotone{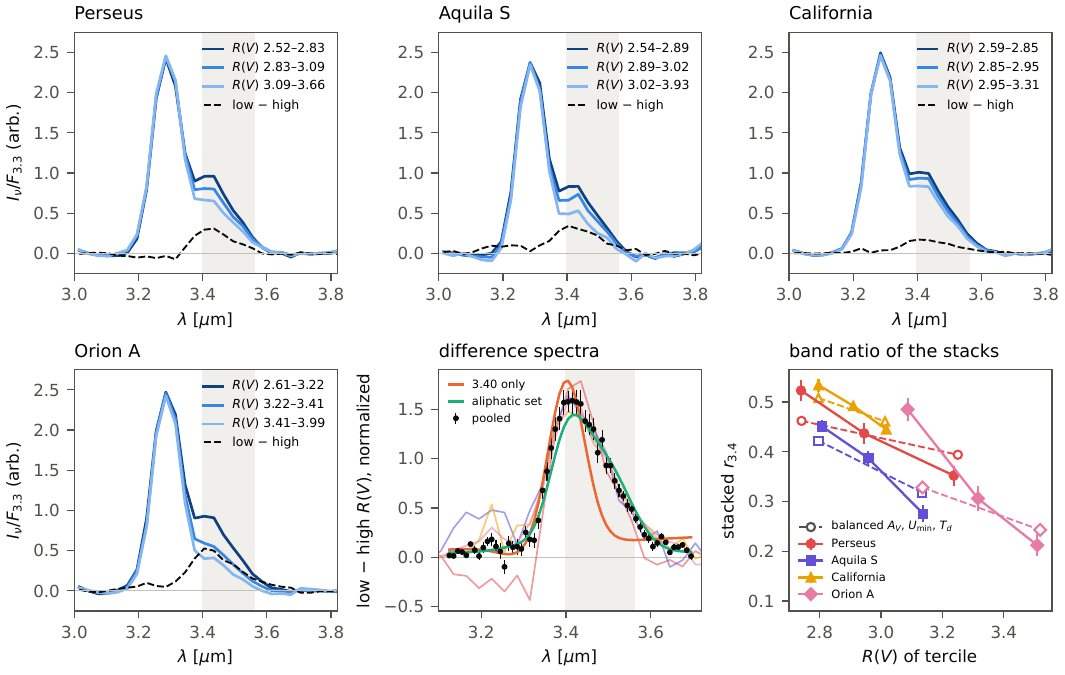}
\caption{SPHEREx Level-2 spectra stacked in terciles of \RV. Each $0.1^\circ$ bin is continuum-subtracted and normalized by its own 3.3\,\um\ flux; dashed lines show the lowest minus the highest tercile, and shading marks 3.40--3.56\,\um. Lower middle: the four unbalanced difference spectra (thin lines), each normalized to its mean over 3.36--3.60\,\um, their weighted mean in 0.01\,\um\ bins (points), and fits of a single 3.40\,\um\ band (orange) and of the aliphatic sub-band set (green). Lower right: stacked ratio $r_{3.4}$ against the median \RV\ of each tercile, for all bins (filled; $0.5^\circ$ block-bootstrap errors) and for the lowest and highest terciles balanced in $A_V$, $U_{\min}$, and $T_d$ (open, at the weighted mean \RV; errors on their difference in Table~\ref{tab:refit}).}
\label{fig:stacks}
\end{figure*}

\begin{deluxetable*}{lcccc}
\tablecaption{Level-2 refits and stacks\label{tab:refit}}
\tablehead{\colhead{} & \colhead{Perseus} & \colhead{Aquila S} & \colhead{California} & \colhead{Orion A}}
\startdata
$N_{\rm bin}$ / exposures & 598 / 348 & 346 / 303 & 569 / 352 & 492 / 403 \\
$\rho_{\rm field}$(\RV, A) & $-0.32$ & $-0.48$ & $-0.69$ & $-0.64$ \\
$\rho_{\rm field}$(\RV, W) & $-0.27$ & $-0.46$ & $-0.56$ & $-0.63$ \\
partial, A / W & $-0.68$ / $-0.60$ & $-0.29$ / $-0.26$ & $-0.35$ / $-0.26$ & $-0.35$ / $-0.33$ \\
partial, IAC map & $-0.56$ & $-0.18$ & $-0.28$ & $-0.25$ \\
$r_{3.4}$, low$\to$high \RV & 0.52, 0.44, 0.35 & 0.45, 0.39, 0.28 & 0.53, 0.49, 0.45 & 0.49, 0.31, 0.21 \\
$\Delta r_{3.4}$ (low $-$ high) & $0.17\pm0.03$ & $0.18\pm0.02$ & $0.09\pm0.02$ & $0.27\pm0.03$ \\
$\Delta r_{3.4}$, leave one field out & 0.14--0.20 & 0.16--0.19 & 0.08--0.11 & 0.23--0.29 \\
median $A_V$, low / high \RV\ & 0.71 / 0.68 & 0.61 / 0.43 & 1.80 / 1.03 & 1.07 / 0.49 \\
$\Delta r_{3.4}$, balanced $A_V,U_{\min},T_d$ & $0.07\pm0.04$ & $0.10\pm0.02$ & $0.05\pm0.01$ & $0.09\pm0.02$ \\
effective bins, low / high & 21 / 32 & 53 / 66 & 106 / 113 & 54 / 108 \\
$\Delta r_{3.4}$, balanced $A_V,T_d,U_{\rm ind}$ & $0.17\pm0.03$ & $0.10\pm0.02$ & $0.05\pm0.01$ & $0.07\pm0.02$ \\
$\Delta r_{3.4}$, within $A_V$ quintiles & $0.17\pm0.03$ & $0.09\pm0.02$ & $0.04\pm0.02$ & $0.10\pm0.05$ \\
$\Delta$(model-A ratio), balanced $U_{\min}$ / $U_{\rm ind}$ & 0.05 / 0.12 & 0.05 / 0.05 & 0.03 / 0.04 & 0.04 / 0.04 \\
excess center / FWHM (\um) & 3.435 / 0.115 & 3.427 / 0.148 & 3.438 / 0.140 & 3.432 / 0.148 \\
sub-band fraction (3.46, 3.51, 3.56\,\um) & 0.43 & 0.42 & 0.47 & 0.45 \\
$\Delta\chi^2$, 3.40 only $-$ sub-band set & 113 & 57 & 142 & 261 \\
\enddata
\tablecomments{$\rho_{\rm field}$ is the Spearman correlation after removing the median rank of each field. A is the Drude-plus-Gaussian model and W the model-free ratio; partials use the controls of Table~\ref{tab:clouds}. Errors on $\Delta r_{3.4}$ are from $0.5^\circ$ block bootstraps (43--72 blocks per cloud) and, for the balanced stacks (Section~\ref{sec:l2}), include refitting the propensity model; with $1^\circ$ blocks the balanced differences are significant at 3.1--$3.7\sigma$ in Aquila~S, California, and Orion~A, and their mean at $5.7\sigma$ ($U_{\min}$) and $7.9\sigma$ ($U_{\rm ind}$). Effective bin numbers are for the $U_{\min}$ set (73 / 99 in Perseus for $U_{\rm ind}$); in Perseus the terciles differ in $U_{\min}$ by $-1.8$ standard deviations before balancing, and after balancing the weighted Kolmogorov--Smirnov distances of all covariates are $\leq0.32$. The last three rows are fits to the unbalanced difference spectra (Appendix~\ref{app:subband}), with errors of 0.002--0.010\,\um\ on the center and 0.006--0.026\,\um\ on the FWHM; the sub-band fraction is the flux in the 3.46, 3.51, and 3.56\,\um\ components (0.30--0.34 of the flux lies within 3.46--3.56\,\um). The balanced spectra give centers of 3.40--3.44\,\um, FWHM of 0.15--0.20\,\um, sub-band fractions of 0.37--0.48, and $\Delta\chi^2=9$--40 ($U_{\min}$ set; 6--127 over both sets), and sub-band fractions of 0.31--0.52 ($U_{\rm ind}$ set). The Perseus profile is affected by a DR1 background systematic (Appendix~\ref{app:subband}).}
\end{deluxetable*}

\subsection{A broad 3.4--3.5\,\um\ excess at low \RV}\label{sec:shape}

The Level-2 refits reproduce the relation seen in the maps. Their 3.3\,\um\ intensities correlate closely with those of the IAC maps ($\rho=0.93$--0.99), and the ratio given by every band model decreases with \RV\ within individual $1^\circ$ fields (Table~\ref{tab:refit}). Twenty-one of the 22 usable fields show a negative correlation.

The stacked spectra show the spectral origin of this correlation (Figure~\ref{fig:stacks}). After normalization the three \RV\ terciles have the same 3.3\,\um\ profile, and the low-\RV\ tercile has additional emission at 3.40--3.56\,\um. The ratio $r_{3.4}$ increases by factors of 1.2--2.3 from high to low \RV. Part of this difference reflects extinction and radiation field: in Orion~A, for example, the low-\RV\ bins have twice the median $A_V$ of the high-\RV\ bins (Table~\ref{tab:refit}). Balancing removes these differences while keeping an \RV\ contrast of 0.21--0.53, and the excess survives it. Balanced in $A_V$, $U_{\min}$, and $T_d$, the ratio is higher at low \RV\ by factors of 1.10--1.35 in Aquila~S, California, and Orion~A, each at 3.5--$4.5\sigma$.

Perseus is the exception, because its terciles overlap little in $U_{\min}$ (Table~\ref{tab:refit}): there the balanced ratio rises by only a factor of 1.17 ($1.5\sigma$). With $U_{\rm ind}$ in place of $U_{\min}$ it rises by 1.51 ($6.6\sigma$), because the Perseus terciles differ in opposite directions in the two radiation-field estimates; the other clouds change little. Combined over the four clouds, the balanced difference is $\Delta r_{3.4}=0.068\pm0.010$ ($6.7\sigma$) with $U_{\min}$ and $8.8\sigma$ with $U_{\rm ind}$. With $U_{\rm ind}$ the clouds scatter by more than their errors ($\chi^2=22.7$ for three degrees of freedom, against 5.4), and random-effects means give $4.9\sigma$ and $3.7\sigma$.

The four clouds show similar difference spectra, and the excess in them is a broad emission component rather than a shift or broadening of the 3.3\,\um\ band. We fit these spectra with components convolved with the channel response (Appendix~\ref{app:subband}). The excess has an intrinsic FWHM of 0.12--0.15\,\um\ and a center at 3.43--3.44\,\um, and the sub-bands at 3.46--3.56\,\um\ carry 42--47\% of its flux. A single 3.40\,\um\ band fits worse than a set of aliphatic sub-bands in every cloud and every bootstrap resample ($\Delta\chi^2=57$--261 for 58 points), whereas a pure 3.40\,\um\ band injected into the data is recovered as narrow (FWHM $\leq0.08$\,\um) and preferred. The balanced difference spectra also prefer the sub-band set in every cloud and for both proxies. One choice in these fits matters: with a quadratic instead of a linear residual baseline, the excess remains broad (FWHM 0.10--0.14\,\um), but a single 3.40\,\um\ band on a convex baseline then fits nearly as well in some clouds (Appendix~\ref{app:subband}).

\section{Discussion}\label{sec:disc}

\subsection{The carrier of the 3.4\,\um\ excess}

Two contributions are commonly considered for the emission near 3.4\,\um: aliphatic C--H in hydrogenated or methylated PAHs, at 3.40, 3.46, and 3.51\,\um, and the $v=2\to1$ hot band of the aromatic C--H stretch near 3.40\,\um\ \citep{Barker1987}, which strengthens in smaller, hotter molecules. More aliphatic C--H at low \RV\ would point to hydrogenation or incomplete aromatization, a stronger hot band to smaller PAHs.

The shape of the excess argues against the hot band, which can match the spectra only together with a broad component beneath it (Appendix~\ref{app:subband}). The sub-bands at 3.46--3.56\,\um\ carry nearly half of the excess, which the $v=3\to2$ transition near 3.51\,\um\ could supply only at 0.4--0.5 times the strength of the $v=2\to1$ band, whereas Boltzmann populations of a harmonic ladder give $\lesssim0.1$ (Appendix~\ref{app:model}).

The 3.3\,\um\ emission efficiency gives an independent test. A stronger hot band requires smaller or more strongly heated PAHs, which also emit more of their energy at 3.3\,\um: in our thermal model (Appendix~\ref{app:model}), raising the hot-band contribution by 0.035 (0.05) raises this fraction by a factor of at least 1.3 (2.5). The data do not show such a rise. Between the balanced \RV\ terciles the model-A ratio rises by 0.03--0.05 (0.12 in Perseus with $U_{\rm ind}$), while \Ithree/$\mathcal{R}$ on the same bins changes by a factor of 0.55--1.08. Wherever the rise exceeds 0.035, a hot-band origin would therefore require at least 17--58\% fewer small PAHs toward low \RV, and the Perseus rise of 0.12 exceeds the hot-band difference between any two model populations (Appendix~\ref{app:model}). Across the sky, too, $P_1$ is lower toward low \RV, whereas smaller or hotter PAHs would raise it.

Aliphatic C--H thus likely carries most of the excess. The spectral shape alone does not exclude a broad plateau of another origin beneath a 3.40\,\um\ band, however, and our harmonic hot-band calculation has not been compared with anharmonic spectra that include Fermi resonances \citep{Mackie2015}. For a linear baseline, the sub-band fractions limit an additional hot band to 17--29\% of the excess, or to 35--45\% if the aliphatic band ratios, which vary between sources \citep{Chown2024}, are higher (Appendix~\ref{app:subband}). Spectra at $\lambda/\Delta\lambda\gtrsim1000$ of low- and high-\RV\ fields could measure the sub-band ratios directly.

The implied change in aliphatic content is small. With a band-strength ratio $A_{3.4}/A_{3.3}\approx1.4$--1.8 per C--H bond \citep{LiDraine2012,Yang2013}, attributing the whole balanced change in the model-A ratio to aliphatic C--H gives an increase of at most 0.02--0.08 in the ratio of aliphatic to aromatic hydrogen. For 2.5 H atoms per aliphatic C and an aromatic H/C of 0.35, the aliphatic share of the PAH carbon increases by at most 0.3--1.2\%. For comparison, this hydrogen abundance ratio is 0.10 in the diffuse gas and 0.42 in the dense gas of NGC~7023 \citep{Boersma2026}.

\subsection{PAH structure and \RV}

If the excess is aliphatic, sightlines with steeper extinction carry more aliphatic C--H at fixed $A_V$ and radiation field, while the 3.3\,\um\ profile is unchanged and neither \qpah\ nor $P_1$ rises consistently. The sky-wide test extends this association beyond the five clouds, although the spectral shape has been measured only in four of them. With $\qpah\approx4$--8\%, the inferred change of 0.3--1.2\% of the PAH carbon amounts to about 0.01--0.10\% of the dust mass, far too little by itself to alter the optical extinction. The 3.4\,\um\ excess must therefore trace a process that also affects the grains responsible for the extinction. This process leaves little trace in the far-infrared emissivity index $\beta$ of the large grains, which is nearly uncorrelated with \RV\ at fixed $T_d$ (Appendix~\ref{app:sky}), as \citet{Singh2026} also find at high Galactic latitudes.

Three kinds of explanation may account for this association. The first is PAH growth. In the scenario of ZHG25, a $\sim$90\% increase in PAH mass lowers \RV\ from 3.1 to 2.5, so our balanced \RV\ contrast of 0.21--0.53 requires 30--80\% more PAH mass, and accreted carbon would make up 24--44\% of the PAHs in the low-\RV\ group. The measured rise in the aliphatic share is small by comparison: if the existing PAHs are chemically unchanged, the accreted material can be at most 3\% more aliphatic than they are in any cloud (also after correcting for noise in \RV; Appendix~\ref{app:3d}). Starting from the diffuse gas of NGC~7023, with about 1.4\% of the carbon in aliphatic form, the accreted material would be about 95\% aromatic. Growth must therefore be accompanied by efficient aromatization, or \RV\ must be set by grains other than PAHs. Enlarging the existing PAHs would also lower $P_1$ and $S_{12}$. Across the sky $P_1$ is indeed lower toward low \RV, but in the five clouds neither quantity decreases consistently, and the systematic uncertainties in $S_{12}$ prevent a firm constraint.

Alternatively, the association may arise in the evolution of amorphous carbon grains. In the THEMIS framework \citep{Jones2013,Jones2017}, ultraviolet processing and hydrogenation set the aliphatic content of small amorphous carbon grains, which also shape the ultraviolet-to-optical extinction curve, and in the models of \citet{Kohler2015} their evolution toward denser gas changes the optical extinction. Such models can be tested against three measurements. At fixed $A_V$ and radiation field, \RV\ falls by $0.039\pm0.002$ for each rise of 0.1 in \rat. Between our balanced groups, which differ in \RV\ by 0.21--0.53, the ratio of aliphatic to aromatic hydrogen rises by at most 0.02--0.08. And across the sky both \qpah\ and $P_1$ are lower toward low \RV.

Finally, the aliphatic content and \RV\ may both respond to density or ultraviolet shielding without a direct link, as the higher aliphatic fraction in the dense gas of NGC~7023 \citep{Boersma2026} and the confinement of longer aliphatic chains to shielded gas in the Orion Bar \citep{Thatte2025} would suggest. Low \RV\ may itself add to the shielding: its steeper far-ultraviolet extinction softens the starlight inside the gas, and aliphatic side groups survive better in softer radiation \citep{YangLi2023}. This effect probably contributes to the relation but is unlikely to dominate it (Appendix~\ref{app:shield}). The rise of the ratio with $A_V$ at fixed \RV, scaled by the extinction curves, accounts for about 10--40\% of the dependence on \RV\ in the pooled samples and 60--80\% in California. Across the sky, that dependence, corrected for noise in \RV, strengthens by only about a quarter when $A_V$ doubles, and the ratio falls with $T_d$ across the sky but not in the clouds.

Mixing of dust populations along the line of sight, another form of common dependence, is also unlikely to produce the correlation: in the clouds it changes little when the cloud's share of the reddening and the foreground fraction are controlled, and across the sky it is nearly as strong where one distance interval dominates the extinction as elsewhere. Mixing within a cloud can be tested once differential \RV\ maps resolve individual clouds.

\section{Conclusions}\label{sec:concl}

Gaia XP extinction curves and SPHEREx PAH maps and spectra link the optical extinction curve to the 3.4--3.5\,\um\ emission of small carbonaceous grains. At fixed $A_V$ and radiation field, the 3.4/3.3\,\um\ ratio rises toward low \RV\ in each of the five clouds studied by ZHG25 and across the sky at $|b|>5^\circ$, where the relation is negative in 117 of 121 tiles. In both samples \RV\ falls by about 0.04 for each rise of 0.1 in the ratio (a lower limit). PAH abundance does not track \RV\ in this way: the \qpah\ partial changes sign between the clouds and the sky, and across the sky both \qpah\ and the 3.3\,\um\ emission per unit dust are lower toward low \RV. In four clouds, the rise of the ratio comes from a broad emission component at 3.40--3.56\,\um, with nearly half of its flux in sub-bands at 3.46--3.56\,\um, which persists when the spectra are balanced in $A_V$, $T_d$, and either radiation-field estimate; this shape favors aliphatic C--H as the main carrier. Steeper extinction curves are thus more closely associated with the aliphatic C--H content of small carbonaceous grains than with PAH abundance, and models in which PAH growth lowers \RV\ must also explain the enhanced 3.4--3.5\,\um\ emission. Resolved spectra of the 3.4\,\um\ sub-bands, SPHEREx spectra of more sightlines, and differential \RV\ maps that isolate individual clouds can distinguish PAH growth followed by aromatization, the evolution of amorphous carbon grains, and a common dependence on density and shielding.

\begin{acknowledgments}
This work was supported by the National Natural Science Foundation of China (No.~12403101), the Scientific Research Fund Project of the Yunnan Provincial Department of Education (No.~2024J0777), the Kunming University Talent Introduction Project (No.~YJL23036), and the Xing Dingyu Academician Workstation of Yunnan Province (No.~202605AF350035). This publication makes use of data products from the Spectro-Photometer for the History of the Universe, Epoch of Reionization and Ices Explorer (SPHEREx), which is a joint project of the Jet Propulsion Laboratory and the California Institute of Technology, and is funded by the National Aeronautics and Space Administration. We thank the IAC team for making their SPHEREx PAH maps public. This work has made use of data from the European Space Agency (ESA) mission Gaia (\url{https://www.cosmos.esa.int/gaia}), processed by the Gaia Data Processing and Analysis Consortium (DPAC, \url{https://www.cosmos.esa.int/web/gaia/dpac/consortium}). Funding for the DPAC has been provided by national institutions, in particular the institutions participating in the Gaia Multilateral Agreement. This work is based in part on observations obtained with Planck (\url{http://www.esa.int/Planck}), an ESA science mission with instruments and contributions directly funded by ESA Member States, NASA, and Canada. This research has made use of the NASA/IPAC Infrared Science Archive, which is funded by the National Aeronautics and Space Administration and operated by the California Institute of Technology. We used Claude (Anthropic) to polish the language of this paper and to assist with writing code. The authors reviewed and verified all text, code and results, and take full responsibility for the content of this paper.
\end{acknowledgments}

\facilities{SPHEREx, Gaia, Planck, IRAS, IRSA}
\software{Astropy \citep{Astropy2022}, HEALPix/healpy \citep{Gorski2005,Zonca2019}, NumPy \citep{Harris2020}, h5py \citep{Collette2013}, SciPy \citep{Virtanen2020}, Matplotlib \citep{Hunter2007}}

\section*{Data availability}
All data used in this study are public: the SPHEREx Level-2 DR1 \citep{SPHERExDR1} and quick-release spectral images at IRSA; the IAC SPHEREx PAH maps released with \citet{CepedaArroita2026}; the Gaia XP extinction-curve catalog and 3-D \RV\ map of \citet{ZhangGreen2025} on Zenodo \citep{ZGdata}; the Planck GNILC and \citet{DraineLi2007} model maps from the Planck Legacy Archive; and the IRIS maps at IRSA. The binned maps, the stacked Level-2 samples, the analysis scripts, and the written plan of the sky-wide test are available on Zenodo (doi:\,\href{https://doi.org/10.5281/zenodo.24458769}{10.5281/zenodo.24458769}).

\appendix
\restartappendixnumbering
\renewcommand{\theHtable}{\thetable}
\renewcommand{\theHfigure}{\thefigure}

\section{Level-2 spectral decomposition}\label{app:subband}
Model B replaces the 3.45\,\um\ Gaussian of model A with narrow sub-bands at 3.40, 3.46, 3.52, and 3.56\,\um; B2 adds a broad 3.42\,\um\ plateau (FWHM 0.20\,\um); C frees the center and width of both components; and W is the model-free ratio of the continuum-subtracted mean intensities over 3.40--3.56 and 3.22--3.34\,\um. All retain a negative correlation with \RV. The refit 3.3\,\um\ intensities exceed the IAC values by a median factor of 1.13--1.17. Two Aquila~S fields near the Galactic plane lose about 90\% of their pixels to source masking and are excluded.

For the decomposition, each of the (2.6--5.9)$\times10^4$ samples of the tercile stacks of a cloud keeps its own wavelength and channel width. The difference between the lowest and highest terciles is binned at 0.01\,\um\ (58 points over 3.12--3.70\,\um), given $0.5^\circ$ block-bootstrap errors, and fitted with a linear residual continuum, a 3.29\,\um\ Drude term, and components convolved with a Gaussian channel response whose FWHM is $s$ times the channel width; the 3.3\,\um\ band of the full stack fixes the wavelength zero point to within 0.0015\,\um. The hot-band model is a 3.40\,\um\ Gaussian (FWHM 0.03\,\um), optionally with a $v=3\to2$ band at 3.51\,\um\ of fixed (0.2) or free relative strength, and the aliphatic model has bands at 3.40, 3.46, 3.51, and 3.56\,\um\ with peak ratios of 1\,:\,0.4\,:\,0.4\,:\,0.15. We also fit one Gaussian of free center and width, and the four sub-bands with free non-negative amplitudes, whose flux fraction in the 3.46--3.56\,\um\ components is the sub-band fraction.

For $s=1$ the aliphatic set gives $\chi^2=42$--78 and the single 3.40\,\um\ band 106--327. A 3.51\,\um\ band of free strength fits as well as the aliphatic set but requires 0.43--0.52 times the strength of the 3.40\,\um\ band. The width of the 3.3\,\um\ band constrains $s$: with its intrinsic FWHM bounded below at 0.02\,\um, the fit reaches this bound in all four clouds for $s=1$, whereas $s=0.8$ gives 0.039--0.049\,\um, close to the typical value of 0.040\,\um\ \citep{vanDiedenhoven2004}. The nominal response ($s=1$) thus favors narrow components: for $s=0.8$ the excess has a FWHM of 0.13--0.17\,\um\ and 46--51\% of its flux in the sub-bands, and $\Delta\chi^2=81$--327. Widening the hot band to 0.05\,\um\ changes $\Delta\chi^2$ by less than 15\%.

The 0.01\,\um\ bins oversample the channel response, so we calibrate $\Delta\chi^2$ by injection. We split the high-\RV\ tercile of each cloud at random by $0.5^\circ$ block, add a synthetic excess scaled to the observed one to every sample of one half, and repeat the binning, bootstrap, and fits (20 realizations per case; noise about $\sqrt2$ above that of the data). The injected profiles are Gaussians with $s=0.8$, 1, and 1.25, a top-hat of the channel width, and a Gaussian core with 20\% Lorentzian wings. Without injected emission, $\Delta\chi^2$ lies between $-1$ and $+13$ (16th--84th percentiles). An injected 3.40\,\um\ band is recovered at 3.40\,\um\ with a median FWHM of 0.02--0.08\,\um\ and a sub-band fraction of at most 0.14, and is strongly preferred (median $\Delta\chi^2$ of $-70$ to $-580$; none of 400 realizations approaches the observed values). An injected aliphatic set is recovered with a FWHM of 0.14--0.16\,\um\ and a sub-band fraction of 0.48--0.53, which an extra 3.40\,\um\ band carrying 25\% or 50\% of the excess lowers to 0.32--0.39 or 0.20--0.27, below the observed 0.42--0.47.

With a quadratic baseline term, which we have not tested by injection, the free Gaussian remains broad (FWHM 0.10--0.13\,\um\ for $s=1$ and 0.12--0.14\,\um\ for $s=0.8$; sub-band fractions 0.38--0.47 and 0.42--0.49), but the preference for the aliphatic set weakens to $\Delta\chi^2=5$--99 and 11--125, in Aquila~S at $s=1$ to values found without injected emission. The single 3.40\,\um\ band then requires a convex baseline that rises at 3.48\,\um\ by 0.03--0.09 of the 3.3\,\um\ peak (20--50\% of the peak of the excess), against at most 0.04 (0.025 outside Perseus) with the aliphatic set. Such a baseline is equivalent to a broad plateau, so the spectra require a broad component but cannot by themselves decide between aliphatic sub-bands and a plateau beneath a 3.40\,\um\ band.

In Perseus, the DR1 reprocessing lowered the continuum-subtracted signal by 1--7\% of the 3.3\,\um\ peak over 3.17--3.55\,\um, most in the fields with the highest ratio of zodiacal to 3.3\,\um\ emission (2.0--2.6, against 1.1--1.2), which contain all of the low-\RV\ bins but only a quarter of the high-\RV\ bins. This adds a negative baseline near 3.2--3.3\,\um\ to the difference spectrum, narrowing the excess from 0.142\,\um\ (QR2) to 0.115\,\um\ and lowering the sub-band fraction from 0.50 to 0.43 (0.147 and 0.130\,\um, 0.53 and 0.47 with the quadratic baseline). In the other clouds every field contains bins from all three terciles, and controlling the zodiacal ratio changes the within-field partials by at most 0.05.

If the aliphatic template places a share $s_{\rm AL}$ of its flux in the 3.46--3.56\,\um\ components and the observed share is $s_{\rm obs}$, an extra hot band can carry at most a fraction $1-s_{\rm obs}/s_{\rm AL}$ of the excess. For $s_{\rm obs}$ one standard deviation below its measured value, 3.46 and 3.51\,\um\ peaks at 0.4 of the 3.40\,\um\ peak ($s_{\rm AL}=0.52$) give 0.17--0.29 (up to 0.30--0.40 in the balanced Orion~A spectra), and peaks at 0.6 and 0.8 give 0.29--0.39 and 0.35--0.45.

\section{Robustness of the map correlation}\label{app:robust}

\subsection{Systematic uncertainties}\label{app:sys}
In Perseus ($\rho_{\rm partial}=-0.40$), the correlation is weakest in the lowest third of 3.4\,\um\ S/N ($-0.28$), as expected from noise, and lies between $-0.22$ and $-0.54$ in every other subsample we tested, including $A_V$ quintiles and terciles of the IAC fit quality and band coverage. The official destriping leaves \rat\ unchanged, and within $0.3^\circ$ strips of ecliptic latitude, along which the residual stripes run, $\rho=-0.38$.

In the other clouds the relation also survives the removal of stripes and large scales. Removing the stripe modes in Fourier space (scales below $2.5^\circ$, wavevectors within $12^\circ$ of the stripe normal) gives partials of $-0.17$ to $-0.43$ (Ursa Major is too sparsely sampled), and subtracting $1^\circ$ median-filtered maps gives $-0.05$ to $-0.21$. Adding $f_{\rm cloud}$, the foreground fraction $f_{\rm fg}=E_{\rm fg}/E_{\rm far}$, and the number of stars per bin to the controls gives $-0.18$ to $-0.40$ (pooled $-0.31\pm0.02$), and omitting any one cloud keeps the pooled partial between $-0.22$ and $-0.35$. In Orion~A, $\rho(\RV,A_V)=-0.73$ and $\rho(\rat,A_V)=+0.79$. In Aquila~S, where the IAC 3.4\,\um\ S/N is lowest (median 4.6 per pixel), our Level-2 refit correlates with \RV\ more strongly than the map does (Table~\ref{tab:refit}).

\subsection{Dependence on control variables and normalization}\label{app:controls}

\begin{deluxetable}{lccccc}
\tablecaption{Pooled within-cloud partial correlations with \RV\ for different control sets\label{tab:robust}}
\tablehead{\colhead{Controls} & \colhead{\rat} & \colhead{\qpah} & \colhead{$\frac{\Ithree}{\mathcal{R}}$} & \colhead{$\frac{\Ithree}{A_V}$} & \colhead{$\frac{\Ithree}{A_V U_{\min}}$}}
\startdata
none                  & $-0.51$ & $-0.28$ & $-0.19$ & $+0.38$ & $-0.06$ \\
$T_d,U_{\min}$        & $-0.38$ & $-0.01$ & $-0.13$ & $+0.18$ & $+0.14$ \\
$A_V$                 & $-0.32$ & $-0.19$ & $+0.03$ & $+0.30$ & $+0.01$ \\
$A_V,T_d$             & $-0.33$ & $-0.17$ & $+0.01$ & $+0.29$ & $+0.01$ \\
$A_V,T_d,U_{\min}$    & $-0.29$ & $-0.02$ & $+0.01$ & $+0.19$ & $+0.14$ \\
$A_V,T_d,U_{\rm ind}$ & $-0.32$ & $-0.16$ & \nodata & \nodata & \nodata \\
$A_V,T_d,U_{\rm ind},U_{\min}$ & $-0.28$ & $-0.02$ & \nodata & \nodata & \nodata \\
\enddata
\tablecomments{Errors are 0.02--0.04. $U_{\rm ind}=\mathcal{R}/A_V$ is a radiation-field proxy independent of the dust-model fit. It shares $\mathcal{R}$ with $P_1$, so $P_1$ is omitted for those rows.}
\end{deluxetable}

Density may affect both PAH processing and grain growth, so Table~\ref{tab:robust} includes control sets with and without $A_V$. The 3.3\,\um\ emission per unit Gaia $A_V$ correlates positively with \RV\ ($+0.19$ to $+0.38$), and \Ithree\ per unit $A_VU_{\min}$ gives $-0.06$ to $+0.14$. The $P_1$ partial ranges from positive in Perseus to negative in Aquila~S. Controlling for $P_1$ changes the \rat\ partial by no more than 0.03 in any cloud. Both $T_d$ and $U_{\min}$ trace the heating of the dust; with $A_V$ and only one of $U_{\min}$, $U_{\rm ind}$, or $T_d$ as controls, the random-effects mean of the \rat\ partial is $-0.26$ to $-0.28$ in the clouds and $-0.30$ to $-0.33$ across the sky.

\subsection{The ZHG25 sample}\label{app:zhg}
Following ZHG25, we also used stars beyond their minimum distances with no upper limit and the coefficients of their Table~1, removed sightlines with partial extinction relative to SFD \citep{SFD1998}, cut on the \qpah\ fit quality, and required more than 70\% of the extinction within 500\,pc, approximated with the median $E(d)$ profile of the stars in $0.25^\circ$ cells. Correlations based on individual stars then have their sign in all five clouds ($\rho=-0.04$ to $-0.21$), and the median \RV\ at $\qpah=8\%$ is 2.87--2.97 in four clouds, consistent with their value of 2.9. From $\qpah=4\%$ to 8\%, the median \RV\ declines by 0.21 and 0.25 in California and Ursa Major, within their range of 0.2--0.5, by 0.13 and 0.09 in Perseus and Aquila~S, and not at all in Orion~A. The pooled partial correlations are $-0.34$ for \rat, $-0.07$ for \qpah, and $+0.08$ for $P_1$, and a stricter selection changes them by at most 0.02.

\subsection{The 3-D \RV\ map}\label{app:3d}
The preliminary 3-D $R_{55}$ map of \citet{ZhangGreen2025} ($N_{\rm side}=256$, 25 distance bins) provides integrated and differential values; we average our bins into its $13.7'$ pixels. The integrated map, evaluated at the midpoint of our stellar distance window, agrees closely with our \RV\ in four clouds ($\rho=0.88$--0.94; Ursa Major has only 19 usable pixels) and gives a pooled \rat\ partial of $-0.30$, against $-0.34$ for our \RV\ on the same pixels, with \qpah\ and $P_1$ near zero. The differential maps, restricted to each cloud's distance range, are much noisier: the rank correlation between neighboring pixels is 0.47--0.73, against 0.80--0.89 for the integrated map and for our \RV, and their agreement with our \RV\ is weak ($\rho=0.23$--0.42). With them the pooled \rat\ partial is $-0.08$, and the relation remains clear only in Aquila~S, where the cloud dominates the column (raw $\rho=-0.36$, and $-0.52$ in the highest third of $A_V$ within that interval).

\subsection{The sky-wide test}\label{app:sky}
We fixed the selection, the controls, and four criteria before computing the sky-wide correlation: a pooled partial correlation below zero by at least $5\sigma$, both from the bootstrap and relative to misaligned maps; more than two thirds of the tiles negative; an unchanged sign and an amplitude changed by less than half when $U_{\rm ind}$ replaces $U_{\min}$, when ecliptic latitude and SPHEREx band coverage are added as controls, or when only $|b|>15^\circ$ is used; and negative values in both Galactic hemispheres and in the inner and outer Galaxy. All four were met: the variants give $-0.27$ to $-0.28$, and the Galactic hemispheres and the inner and outer Galaxy $-0.27$ to $-0.33$. The written plan with these criteria is deposited on Zenodo with the analysis code (see Data availability).

The integrated $R_{55}$ of the 3-D map is taken at the farthest of its 25 distance bins with a valid value, beyond 1\,kpc for 99\% of the selected pixels. The 3.4\,\um\ S/N of a $13.7'$ pixel is its mean intensity divided by the mean error over $\sqrt{N/9}$, where $N$ is the number of unmasked $0.86'$ pixels and the factor 9 allows for the $2.6'$ beam. We excluded circles around $\lambda$~Ori ($5^\circ$), $\rho$~Oph ($3^\circ$), Orion~B ($4^\circ$), CrA and Cha~I ($2^\circ$), NGC~7023 ($1^\circ$), the Pleiades ($2^\circ$), and the LMC and SMC ($6^\circ$ and $3.5^\circ$). Tile errors come from bootstrap resampling of $0.9^\circ$ parent pixels ($N_{\rm side}=64$).

To test whether unrelated large-scale structure produces the correlation, we read \RV\ at Galactic longitudes shifted by $\pm10^\circ$ to $\pm40^\circ$ in steps of $2^\circ$, keeping all other quantities in place; the 32 shifted maps give $+0.005\pm0.016$. This scatter exceeds the bootstrap error of the pooled value (0.012), as expected if the 3-D map is correlated on scales larger than the $0.9^\circ$ blocks. The shifts overlap and are not independent, so they show the size of chance correlations but cannot calibrate the probability of the observed value. Tiles of $7.3^\circ$ give $-0.26$, and the two ecliptic hemispheres $-0.28$ and $-0.31$. The remaining tests in this section were added after the planned analysis. Polynomial controls, the 3.4\,\um\ S/N, the Planck radiance, ecliptic latitude, and coverage, or partials within $A_V$ deciles of each tile, give $-0.24$ to $-0.29$. Without $A_V$ among the controls, the partial is $-0.37\pm0.01$ ($T_d$ and $U_{\min}$) or $-0.38\pm0.01$ ($T_d$ alone). The S/N cut removes few pixels (median S/N 26, 10th percentile 10); in the half and the quarter of the pixels with the highest S/N (median $A_V$ of 0.97 and 1.17) the partial is $-0.36\pm0.01$ and $-0.36\pm0.02$, and that of \qpah\ $+0.12\pm0.02$ in both.

Because the sky-wide \RV\ comes from a preliminary map, we recomputed it from the stars in five $10^\circ\times10^\circ$ fields, drawn at random among tiles with $10^\circ\le|b|\le70^\circ$ before the stars were retrieved, with the cuts and estimator of Section~\ref{sec:data}, stars at 1--3\,kpc, and pixels with at least five stars (median 61--121). On the 832--1526 pixels of each field, stellar and map \RV\ correlate with $\rho=0.60$--0.85, and the \rat\ partial is negative in every field with both ($-0.08$ to $-0.52$ with stellar \RV, $-0.07$ to $-0.37$ with the map). The inverse-variance means are $-0.26\pm0.02$ and $-0.21\pm0.02$ ($-0.26\pm0.02$ with $A_V$ also from the stars), so the map dilutes the relation rather than producing it.

We averaged the GNILC dust emissivity index $\beta$ \citep{Planck2016XLVIII} into the same pixels. At fixed $A_V$, $T_d$, and $U_{\min}$, $\beta$ is nearly uncorrelated with \RV\ ($+0.01\pm0.02$; median raw tile $\rho=-0.09$) and with \rat\ ($-0.02\pm0.01$). Adding $\beta$ as a control gives $-0.290\pm0.012$, and replacing $T_d$ by $\beta$ gives $-0.301\pm0.012$.

The tiles differ by more than their errors ($\tau=0.12$), but a random-effects meta-regression on tile properties (median $A_V$, $U_{\min}$, $\beta$, $|b|$, and peak dust density, the largest share of $A_V$ in one distance bin of the 3-D map, the spread of \RV, and two noise indicators) reduces $\tau$ only to 0.11, and with an approximate noise correction the partial within thirds of each property stays between $-0.30$ and $-0.39$ ($-0.35$ to $-0.38$ across thirds of the single-bin share).

For the slopes, \RV\ and \rat\ are residualized within each cloud or tile on cubic polynomials of the ranks of $A_V$, $T_d$, and $U_{\min}$, and the residual \RV\ is fitted linearly against the residual ratio after the 1\% tails of each are trimmed; fits to the medians of ten deciles are 10--15\% steeper ($-0.42\pm0.08$ and $-0.45\pm0.02$ per unit ratio). The pipeline uncertainties overpredict the residual variance of the ratio in three clouds, so we take its reliability from the correlation of the residuals between adjacent bins or pixels (0.68--0.80 in the clouds, median 0.64 in the tiles). This is a lower limit, so the corrected slopes, $-0.51\pm0.08$ and $-0.61\pm0.03$, are upper limits to the steepness. On the pixels of the five star-check fields, stellar \RV\ gives $-0.34\pm0.03$ and the map $-0.24\pm0.03$ (inverse-variance means; steeper with stellar \RV\ in four fields). Across the central 80\% of the residual ratio, \RV\ changes by 0.05--0.15 in the clouds and by a median of 0.08 in the tiles.

\subsection{Starlight hardness and shielding}\label{app:shield}
Here we test whether starlight softened by the steeper far-ultraviolet extinction at low \RV\ can explain the relation. These tests, the control sets with a single heating proxy (Appendix~\ref{app:controls}), and the normalization by the 25\,\um\ band (Appendix~\ref{app:size}) were added after the main analysis.

The expected softening is small compared with the range of starlight over which \citet{YangLi2023} measured aliphatic fractions. We attenuate the interstellar radiation field of \citet{Mathis1983} with the \citet{Cardelli1989} curves through $A_V/2$, the middle of a slab illuminated from both sides, and measure its hardness by the fraction $f_{\rm FUV}$ of the 2--13.6\,eV photons with energies above 6\,eV. The mean extinction over 1000--2000\,\AA\ is 3.46 and 2.94 times $A_V$ for $\RV=2.8$ and 3.2. At $A_V=0.3$, 0.6, 1, and 2 the lower \RV\ reduces $f_{\rm FUV}$ by 0.03, 0.05, 0.08, and 0.16\,dex and the mean photon energy by 0.03--0.06\,eV. Blackbodies of 6500 and 30\,000\,K, typical of the stars in their aliphatic-rich protoplanetary nebulae and aliphatic-poor photodissociation regions, differ by 2.0\,dex and 3.7\,eV.

The dependence on \RV\ also strengthens with $A_V$ less than softening alone predicts. If the hardness alone set the ratio, the slope of the ratio on \RV\ at fixed $A_V$ (the inverse regression to that of Appendix~\ref{app:sky}) would grow in proportion to $A_V$. In thirds of $A_V$ within each tile (median $A_V$ of 0.38, 0.53, and 0.76), the noise-corrected slopes are $-0.29\pm0.02$, $-0.35\pm0.02$, and $-0.37\pm0.02$ per unit \RV; the mean slopes of the clouds are $-0.35\pm0.09$ (without Ursa Major, which has too few adjacent bins for the correction), $-0.41\pm0.11$, and $-0.39\pm0.11$. Without the correction, the slope strengthens from $-0.13\pm0.01$ to $-0.21\pm0.01$ across the sky and from $-0.11\pm0.02$ to $-0.21\pm0.05$ in the clouds between the lowest and highest thirds, because \RV\ is noisier at low $A_V$; in the clouds this test therefore depends on the correction.

The rise of the ratio with $A_V$ gives an estimate of the contribution of softer starlight, about 10--40\% of the dependence on \RV\ in the pooled samples. At fixed \RV, $T_d$, and $U_{\min}$, the ratio rises by $0.16\pm0.02$ (clouds) and $0.10\pm0.01$ (sky) per magnitude of $A_V$, and in the model a change of 1 in \RV\ is equivalent in hardness to 0.44 (clouds) or 0.31 (sky) mag of $A_V$ at their median $A_V$. The hardness would therefore give slopes on \RV\ of about $-0.07$ and $-0.03$, against the measured $-0.41$ and $-0.34$ ($-0.17$ and $-0.18$ without the noise correction). The share is 9--29\% in four of the clouds and 60\% in California, where $A_V$ is highest (29--68\% and 78\% without the noise correction). Other causes of the rise with $A_V$ would lower this share, and the uncorrected noise in $A_V$, which flattens the rise, would raise it; the slab model neglects scattering and clumping.

If intense or hard starlight removed the aliphatic groups, the ratio would fall with the heating of the dust. It falls with $T_d$ across the sky but not in the clouds: at fixed \RV\ and $A_V$, the partial correlation is $-0.14\pm0.02$ across the sky, negative in 82\% of the tiles, and $0.00\pm0.06$ in the clouds. With $T_d$ also fixed, the partial with $U_{\min}$ is $-0.05\pm0.01$ across the sky and $-0.03\pm0.05$ in the clouds, and that with $U_{\rm ind}$ is $+0.12\pm0.02$ and $-0.16\pm0.10$. In the clouds, the partial with the IRAS 25/100\,\um\ color of the IRIS maps \citep{MivilleDeschenes2005}, which rises with the heating of the smallest grains, is $+0.08\pm0.02$ at fixed \RV, $A_V$, $T_d$, and $U_{\min}$, and adding this color to the controls leaves the \RV\ partial at $-0.26$.

\section{PAH emission model}\label{app:pahmodel}

\subsection{Hot band}\label{app:model}
We calculate the radiative cooling of a PAH containing $N_{\rm C}$ carbon and $N_{\rm H}=\sqrt{6N_{\rm C}}$ hydrogen atoms after it absorbs a photon of energy $E_0$. The vibrational modes follow \citet{DraineLi2001}: C--H stretching, in-plane, and out-of-plane modes at 3030, 1160, and 886\,cm$^{-1}$, and C--C modes drawn from two-dimensional Debye spectra with $\Theta=863$ and 2504\,K. In the thermal approximation the molecule has a temperature $T(E)$ at internal energy $E$, and the energy radiated in mode $j$ during cooling is $\int_0^{E_0}P_j(T)/P_{\rm tot}(T)\,dE$. We treat the C--H stretch as a harmonic ladder with $A_{v\to v-1}=vA_{10}$ and separate the $v=1\to0$ fundamental from the $v\geq2$ emission at 3.40\,\um\ and longer wavelengths. We calculate the hot-band-to-fundamental energy ratio $h$ and the fraction $f_{3.3}$ of the absorbed energy emitted in the whole 3.3\,\um\ complex.

For populations we adopt a log-normal mass distribution in radius ($\sigma=0.4$, peak $a_0=3$--7\,\AA) truncated at $N_{\rm C}\geq20$, and photon energies of 6--12\,eV weighted for the interstellar radiation field or for harder and softer spectra. The resulting $h$ is 0.03--0.06 for the interstellar field and at most 0.08 (0.10 with truncation at $N_{\rm C}\geq16$). Between any two populations whose $h$ differs by 0.05 or 0.035, $f_{3.3}$ changes by at least a factor of 3.3 or 1.4. These factors become 2.5--5.1 and 1.3--1.4 when the C--H stretch strength is halved or doubled or the C--C strengths are tripled, as for ions. No two populations considered here differ by 0.10 in $h$. The thermal approximation overestimates the temperature of the smallest PAHs, so these limits on the hot band are upper limits.

\begin{figure}
\plotone{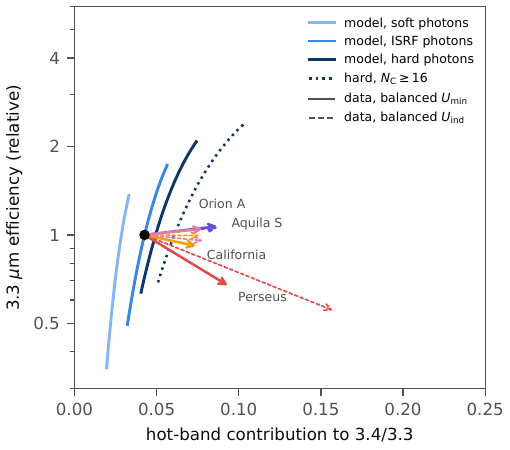}
\caption{Thermal emission model of the hot band. Curves trace PAH populations of varying characteristic size for three photon spectra (dotted: hard spectrum with $N_{\rm C}\geq16$). The abscissa is the hot-band contribution to the model-A ratio, and the ordinate is the fraction of absorbed energy emitted at 3.3\,\um\ relative to a reference population (black dot). Arrows show the observed change from the high-\RV\ to the low-\RV\ tercile of the Level-2 bins balanced in $A_V$, $U_{\min}$, and $T_d$ (solid) or in $A_V$, $T_d$, and $U_{\rm ind}$ (dashed), with the whole change in the model-A ratio placed on the abscissa and the change in \Ithree/$\mathcal{R}$ (from the maps) on the ordinate.}
\label{fig:model}
\end{figure}

Figure~\ref{fig:model} compares the model with the data (Section~\ref{sec:disc}). In Perseus, a hot-band origin would require the emission efficiency to rise while \Ithree/$\mathcal{R}$ falls by a factor of 1.5--1.8. For the same harmonic ladder with Boltzmann populations, $I(3\to2)/I(2\to1)$ integrated over the cooling is at most about 0.1; anharmonicity mainly shifts the higher transitions to longer wavelengths.

\subsection{Size indicator}\label{app:size}
The 12\,\um\ map follows \Ithree\ closely ($\rho=0.74$--0.90 in four clouds, 0.50 in Ursa Major). To predict the change in $S_{12}$, we assume that the 12\,\um\ band receives a fixed share of the energy not emitted at 3.3\,\um, so that $S_{12}\propto f_{3.3}/(1-f_{3.3})$ with $f_{3.3}$ from Appendix~\ref{app:model}; a 90\% mass increase at fixed number scales the radii by 1.24, and detailed emission models predict the same direction of change \citep{Draine2021}.

The positive Perseus correlation persists without IC~348 and NGC~1333 ($+0.39$) and with the IRAS 25/100\,\um\ ratio, a heating indicator, as a control ($+0.33$), but it arises entirely on scales above $1^\circ$ ($+0.03$ below) and halves within $0.5^\circ$ strips of ecliptic latitude ($+0.17\pm0.03$), as expected for residual zodiacal light in the 12\,\um\ map; the \rat\ signal persists below $1^\circ$ ($-0.16$) and within the strips ($-0.32$). Without controls, $S_{12}$ is 4--38\% higher in the lowest \RV\ tercile than in the highest in four clouds. Normalizing \Ithree\ by the IRIS 25\,\um\ band instead gives a similar pattern: the partial with \RV\ is $+0.41$ in Perseus and $-0.09$ to $+0.18$ in the other clouds. The indicator also depends on the hardness of the radiation field and on PAH charge, which our data do not constrain.

\bibliography{refs}{}
\bibliographystyle{aasjournal}

\end{document}